\documentclass[intlimits,twoside,a4paper]{article}

\usepackage[utf8]{inputenc}

\usepackage{multirow}
\usepackage[eqsecnum]{cmpj3}

\usepackage{bm}

\issue{2026}{29}{4}{43604}
\doinumber{10.5488/CMP.29.43604}

\title[Thermal stability of HEWL]%
{Water isotope and salt effects on the thermal stability of hen egg-white lysozyme%
\thanks{Dedicated to the 70th birthday of Prof. Andrij Trokhymchuk.}}
\author[L. Rajteri\v{c}, S. Brudar, T. Majdi\v{c}, B. Hribar-Lee]{L. Rajteri\v{c}\orcid{0009-0005-0373-6368}, S. Brudar\orcid{0000-0002-5742-3253}, T. Majdi\v{c}\orcid{0009-0001-6890-7181}, B. Hribar-Lee\orcid{0000-0002-9029-588X}}
\address{
 Faculty of Chemistry and Chemical Technology, University of Ljubljana, Ve\v{c}na pot 113, SI-1000 Ljubljana, Slovenia
}


\date{Received 1 July 2026; revised 26 August 2026; accepted 30 October 2026; published 30 December 2026}

\begin{document}

\maketitle

\begin{abstract}
The influence of the hydrophobic effect on the thermal stability of hen egg-white lysozyme (HEWL) in regular water (H$_2$O), deuterated water (D$_2$O), and in the presence of different salts (NaCl, NaBr, CaCl$_2$, and Na$_2$CO$_3$) was studied using circular dichroism (CD) and differential scanning calorimetry (DSC). The results are consistent with the thermodynamic principles of protein unfolding. CD and DSC measurements showed that changes in secondary structure and thermodynamic parameters (enthalpy, entropy, free energy) are largely influenced by the solvent and the ions present. In all investigated systems, D$_2$O enhanced the thermal stability of HEWL relative to H$_2$O, as evidenced by higher melting temperatures and differences in the thermodynamic parameters of unfolding between the two solvents. The observed stabilization is consistent with stronger hydrophobic interactions in D$_2$O than in H$_2$O. By contrast, the effect of dissolved ions depended on their hydration properties, with the observed trends in protein thermal stability suggesting a relationship with ion hydration free energies. These results demonstrate that both solvent isotope substitution and ion-specific hydration play important roles in determining the thermal stability of HEWL.
%
%
\printkeywords
%
\end{abstract}

\section{Introduction}

The hydrophobic effect is the primary thermodynamic force contributing to the stability of the globular protein structure in aqueous solutions. When a polypeptide chain folds into a globular structure, nonpolar amino acid residues are distributed inside the folded protein, which reduces their contact with surrounding water molecules and promotes favorable van der Waals interactions between them. At the same time, hydrogen bonds form between polar amino acid residues and the amino acid backbone \cite{Dill1990,Dobson1998,Baldwin2016}. Both processes contribute to a decrease in the enthalpy of folding, which is a thermodynamically favorable process. From a thermodynamic point of view, both, enthalpy and entropy contribute to the hydrophobic effect, but the influence of the latter, which stems from the behavior of water molecules and nonpolar amino acid residues, is much greater. The native state, when nonpolar residues are exposed to the solvent, is entropically unfavorable for the solvent, as water molecules through formation of hydrogen bonds form  clathrates around hydrophobic groups. Upon protein folding, these structured water molecules are released, leading to an increased solvent entropy and stabilization of the folded state, despite a decrease in protein conformational entropy. This contributes to the negative Gibbs free energy of folding, $\Delta$G$_{\text{fold}}$. Consequently, the more negative $\Delta$G$_{\text{fold}}$ is, the more stable the protein will be in its folded state, while a higher $\Delta$G$_{\text{fold}}$ favors the unfolded state of the protein, or aggregation due to the disruption of the protein hydration shell \cite{Dill1990}.

Since hydrogen bonding plays a major role in hydrophobic effect affecting its network would reflect the changed stability of a protein native structure. It had been shown previously that by replacing H$_2$O by deuterated water, D$_2$O, leads to an increase of the unfolding temperature \cite{Makhatadze1995}, which is mostly due to the reduced protein surface area in contact with the solvent leading to a more compact globular shape~\cite{Cioni2002}. Further, it was established that deuterium bonds are stronger than hydrogen bonds by $\sim$ 0.1 to 0.2~kcal/mol, expected to lead to a commensurate increase in the hydrophobic interaction \cite{Chakrabarti1999,Chen2002}. On the other hand, other authors report that enthalpic and entropic effects upon protein unfolding cancel each other out, attributing the stabilizing effect to reduced protein flexibility \cite{Efimova2007}. More recent work also shows that the stabilization of protein in D$_2$O is principally a solvent effect involving water-water and water-protein interactions, altered protein hydration, compactness, and dynamics \cite{Giubertoni2023}.

On the other hand, protein stability can be affected by the addition of salts. Experiments have shown that strongly hydrated anions (kosmotropes) can stabilize proteins, whereas weakly hydrated anions (chaotropes) and strongly hydrated cations may destabilize them, stabilization being associated with a reduction in the solvent-accessible surface area of the protein, while destabilization is associated with an increase in the solvent-accessible surface area \cite{Collins2004}. Understanding the molecular origins of ion-specific effects requires consideration of water structure and hydration-mediated interactions, which were investigated theoretically by Trokhymchuk and co-workers \cite{Trokhymchuk1992,Trokhymchuk1999}. It is known that kosmotropic anions are characterised by their capability to stabilize proteins, as they are highly hydrated and therefore at least partially excluded from the protein surface \cite{Tadeo2007,Francisco2019}. The modulation of the hydrophobic effect due to salts is generally described by the Hofmeister series, in which ions are classified according to the strength of their influence on the hydrophobic effect \cite{Hribar2002}. In general, the Hofmeister series of ions correlates with their hydration free energy \cite{Janc2016}.

Although the effects of deuterated water, and ions on the hydrophobic stability of proteins have been studied separately \cite{Efimova2007,Kresheck1965,Fujita1979,Makhatadze1995,Giubertoni2023}, thermal-unfolding studies comparing hen egg-white lysozyme (HEWL) in H$_2$O and D$_2$O in the presence of the same set of simple inorganic salts at low concentrations, which would contribute to a better understanding of the influence of deuterated water on protein stability, remain limited. In this paper, we present a comparative study of the effects of selected kosmotropic and chaotropic ions on the thermal stability of HEWL in H$_2$O and D$_2$O.

The paper is organised as follows. After this brief Introduction, the Materials and methods used are described, followed by the Results and Discussion. The Conclusions are given at the end.

\section{Materials and methods}
\subsection{Materials and solution preparation} 
Hen egg-white lysozyme (HEWL), NaCl, CaCl$_2$, and Na$_2$CO$_3$ were purchased from Merck, and NaBr was purchased from Honeywell. Deuterated water with nominal isotope purity 99.8\% was purchased from Thermo Fisher Scientific. All the solutions were prepared with either Milli-Q water, or deuterated water, to avoid buffer specific effects \cite{Brudar2021}. The HEWL solutions were dialysed against Milli-Q water at room
temperature by using 5 mL Spectra/Por float-a-lyzer G2 dialysis tubes with a 3.5 kDa cut-off. The solvent was exchanged three times within 24 h. Due to a certain amount of sample dilution after dialysis, HEWL solutions were repeatedly concentrated,
using 15 mL Amicon Ultra-15 centrifugal units at 5000 rpm at 277 K, until HEWL reached an approximate concentration of 6 mg/mL. Protein concentrations were determined spectrophotometrically using the HEWL extinction coefficient of 2.64 mL mg$^{-1}$ cm$^{-1}$ at 280~nm and separately in ordinary and deuterated water \cite{Aune1969}. To prepare deuterated samples, HEWL solutions were diafiltered against deuterated water using 15 mL Amicon Ultra-15 centrifugal units at 5000 rpm at 277 K. The diafiltration volume was six times larger than the volume of the sample in order to obtain a suitable level of solvent exchange. The samples in D$_2$O were refrigerated for 24 h prior to measurements in order to further promote equilibration of exchangeable protein protons with the deuterated solvent. pH of the final solutions was determined using pH-meter; for samples prepared in D$_2$O, the apparent pH meter reading (pH*) was converted to pD using the correction pD = pH* + 0.41. The pH (pH*) of all solutions are given in table \ref{tab:pH_values}. Note that for all non-carbonate salts, the pH remains essentially unchanged upon salt addition, and is within the range where the charge of HEWL molecules does not change \cite{Brudar2019}. The pH of Na$_2$CO$_3$ salt solutions, however, is around 11, where the calculated net charge of HEWL molecules is $-2$ \cite{Brudar2019}. Since it had been shown previously that HEWL is stable at this pH \cite{Murakami1997,Bakshi2013,Hameed2009}, we did not use further adjustments, in order to avoid introducing additional ions into the system.

Since ion-specific effects were studied, salts were compared at equal molar concentration (10 mM, or 20 mM) rather than at equal ionic strength.  At the salt concentrations studied, the ionic strength is high enough for ion-specific effects to be measurable.

\begin{table}
\begin{center}
\caption{Measured pH and the calculated pD values of HEWL-salt solutions. The concentration of all salts was 10 mM and HEWL was at 3 mg mL$^{-1}$.}
\label{tab:pH_values}
\vspace{0.3cm}
\begin{tabular}{ c c c }
Solution  & pH$_{\text{H}_{2}\text{O}}$ & pD$_{\text{D}_{2}\text{O}}$ \\ 
HEWL & 5.5 & 5.8 \\
HEWL + Na$_2$CO$_3$ & 10.7 & 11.3 \\
HEWL + NaCl & 6.0 & 6.4 \\
HEWL + NaBr & 6.0 & 6.4 \\
HEWL + CaCl$_2$ & 6.0 & 6.4 \\
\end{tabular}
\end{center}
\end{table}

\subsection{Circular dichroism (CD)} 
We performed CD measurements at $\lambda=222$ nm in the temperature range from 293~K to 363~K to obtain the melting curves of the protein. Measurements were carried out on Jasco J-1500 CD spectrometer using a quartz cuvette with 0.1 cm path length. The HEWL concentration was 0.5~mg/mL, and the concentration of salts was 20 mM. The obtained CD spectra were presented as mean residue ellipticity [$\theta$], which is calculated with the subsequent equation:
\begin{equation}
[\theta] = \frac{\theta \cdot 0.0001 \cdot M_{0}}{\gamma \cdot l},
\end{equation}      
where, $\theta$, $l$ and $\gamma$ represent the measured ellipticity in milli-degrees, path length in cm and the HEWL concentration in mg/ml, respectively. $M_{0}$ denotes the mean residue mass that can be expressed as $M_{0} = M_{2} /(N - 1)$, where N is the number of amino acids composing the protein ($N=129$ for HEWL) and $M_{2} = 14.3$~kDa for HEWL. The calculated value of $M_{0}$ for HEWL is $111.718 \times 10^{3}$ mg mol$^{-1}$.

\subsection{Differential scanning calorimetry (DSC)}
\subsubsection{Sample measurement and data analysis}
Differential scanning calorimetry (Nano DSC, TA Instruments) was used to determine the thermal unfolding of HEWL in the temperature range 303–363 K. The heating and cooling rate were set to 1~K~min$^{-1}$ at a pressure of 3.0 atm. Prior DSC measurements, all samples were degassed for about 20--30 minutes using ThermoVac degassing station (MicroCal). The HEWL concentration was 3 mg/mL, and the concentration of salts was 10 mM. Excess heat capacity curves, $\Delta$C$_{p}$, were obtained by subtracting the corresponding solvent reference thermogram from the protein thermogram, followed by sigmoidal baseline subtraction. The melting temperatures were obtained directly from the DSC thermograms as the temperature corresponding to the maximum excess heat capacity peak. The calorimetric enthalpy of unfolding, $\Delta H_{\text{cal}}$, was determined by integration of the resulting thermograms. Two independent sets of measurements were performed, and the reported uncertainties reflect the variability between these measurements.

\subsubsection{General thermodynamic two-state model}
To determine the heat capacity change upon unfolding, $\Delta$C$_{p}$, the buffer-subtracted and molar-normalized thermograms were additionally analyzed using General model within NanoAnalyze software~\cite{TAInstruments2024}. The General model is a thermodynamic fitting model implemented in NanoAnalyze that describes the temperature-dependent heat capacity profile of protein unfolding. It accounts for the contributions of both the folded and unfolded protein states and the temperature-dependent change in their populations during the unfolding transition. By fitting the entire thermogram, including the pre- and post-transition regions, the model determines the melting temperature ($T_{\text{m}}$), unfolding enthalpy ($\Delta H$), and heat capacity change upon unfolding ($\Delta C_p$). The fitting procedure also includes two parameters describing the offset and slope of the pre-transition baseline, thereby accounting for its temperature dependence. The heat capacity change is determined from the difference between the heat capacities of the unfolded and folded states. In contrast to determination of $\Delta$C$_{p}$, no sigmoidal protein baseline was subtracted prior General model fitting, since the pre- and post-transition heat capacity is needed for determining $\Delta$C$_{p}$. The following standard thermodynamic relations, according to \cite{Seelig2023,Privalov1997}, were used to calculate the thermodynamic parameters of unfolding ($\Delta$$H$, $\Delta$$S$, $\Delta$$G$):

\begin{equation}
\Delta H (T)= \Delta H (T_{\text{m}}) + \int_{T_{\text{m}}}^{T} \Delta C_p \, \rd T,
\end{equation}
\begin{equation}
\Delta S (T)= \Delta H (T_{\text{m}})/T_{\text{m}} + \int_{T_{\text{m}}}^{T} \Delta C_p \, \rd \,\ln T,
\end{equation}
\begin{equation}
\Delta G = \Delta H - T \Delta S.
\end{equation}      

The thermodynamic functions were evaluated at a common reference temperature of 298.15 K, allowing the Gibbs free energies of unfolding to be compared between the investigated systems.

\section{Results and discussion}

\subsection{CD results}
By measuring the molar ellipticity of the sample at a characteristic wavelength ($\lambda= 222$ nm) at different temperatures, we can monitor the thermal stability of the secondary structure of the protein, or its unfolding, in which a proportion of the secondary structure is lost. 

\begin{figure}[h]
\centering
\includegraphics[width=4.5 cm,angle =-90]{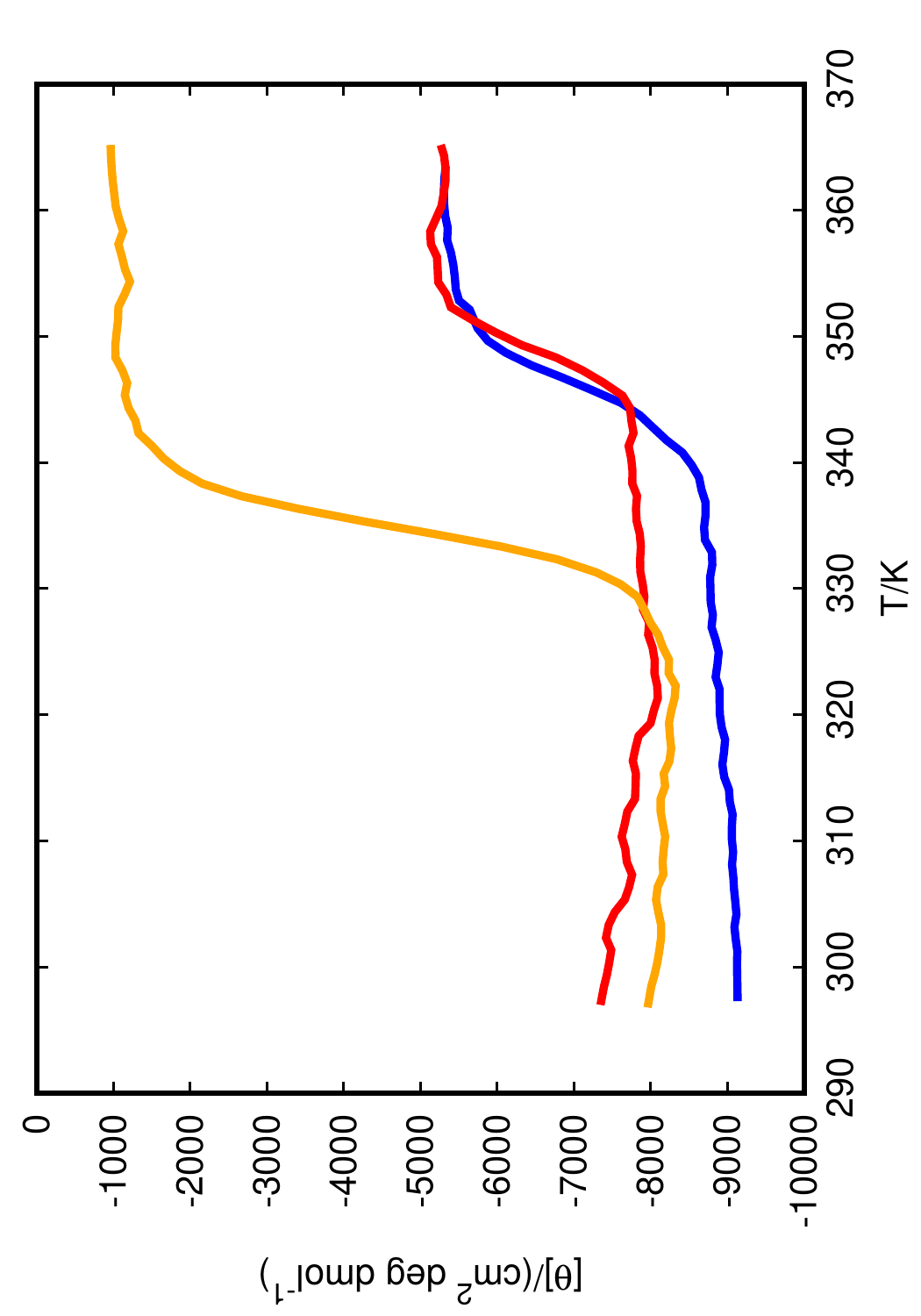}
\includegraphics[width=4.5 cm,angle =-90]{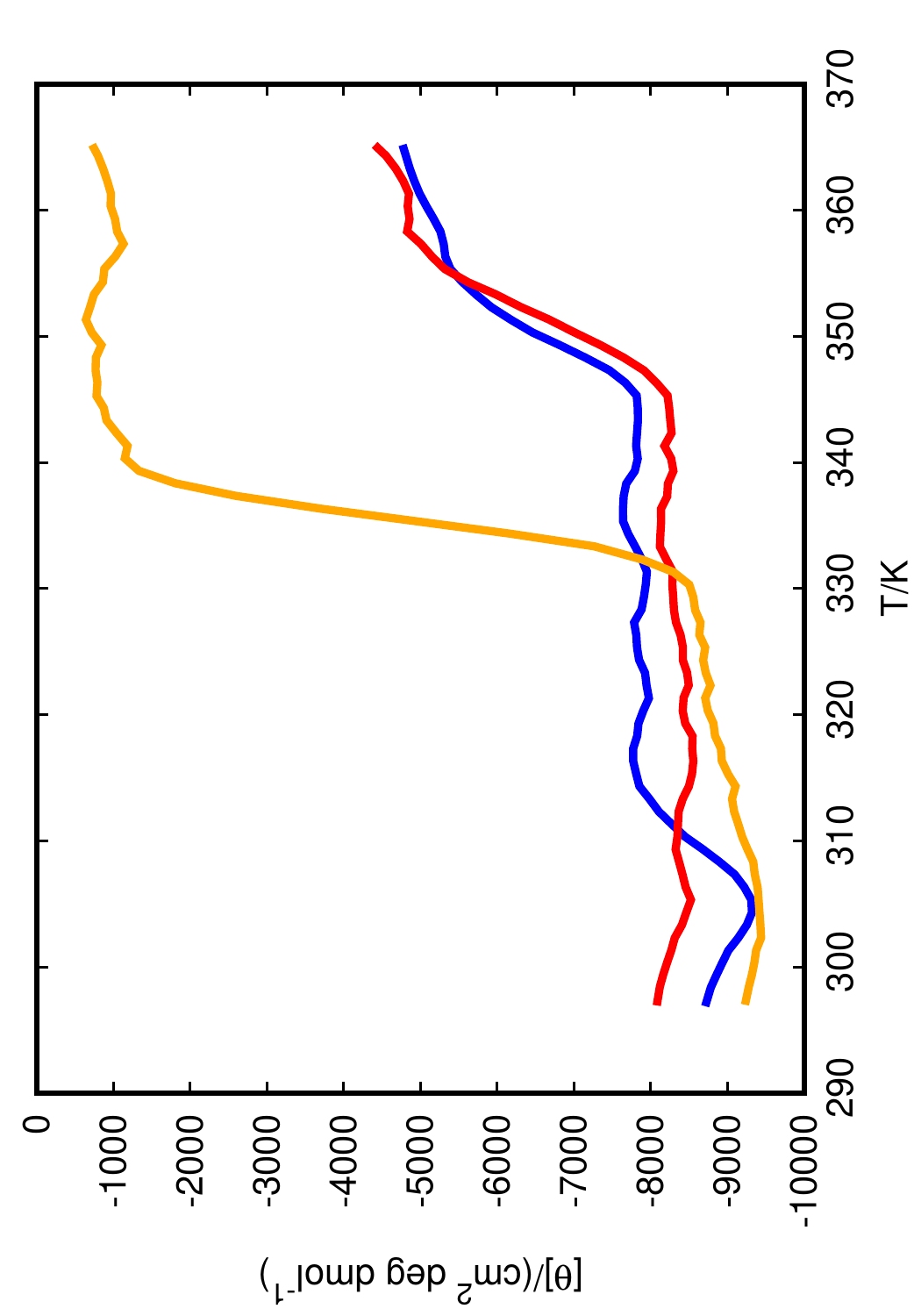}
\caption{(Colour online) The CD melting curves for 0.5 mg/mL HEWL solutions  in water (blue), 20 mM NaBr solution (red), and 20 mM Na$_2$CO$_3$ solution (orange). Left-hand: results for H$_2$O, and right-hand: results for D$_2$O.} 
\label{fig:CD_melt}
\end{figure}   

The results for the measured melting curves obtained by CD spectrometry for pure solvent and two salts are shown in figure \ref{fig:CD_melt}. The curves for the other salts are similar to those of NaBr and are omitted for clarity. One can see that the melting curve for Na$_2$CO$_3$ is shifted much further to the left compared to the other salts, indicating that the carbonate ion destabilizes the protein structure and causes the unfolding to occur at a temperature approximately 15 degrees lower than without this ion. The carbonate ion also has by far the most negative free energy of hydration ($-1315$~kJ/mol, compared to $-340$~kJ/mol for chloride \cite{Marcus1991}), indicating its strong hydration. It can be inferred that the strongly hydrated carbonate ion removes water molecules from the protein surface, reducing its thermal stability. Alternatively, it may form specific interactions with the protein, thus destabilizing its structure. Since carbonate salt also increases the pH of the solutions, and consequently reduces the net protein charge, this could also contribute to a decreased thermal stability. However, additional measurements would be needed to confirm whether changes in the protein charge contribute to the observed destabilization.

Bromide and chloride ions, both chaotropes, unlike carbonate ions, stabilize the protein structure, as denaturation occurs at a slightly higher temperature compared to pure solvent. This can be explained by the exclusion of these ions from the protein surface \cite{Tadeo2007,Francisco2019}.

\begin{figure}[h]
\centering
\includegraphics[width=7 cm,angle =-90]{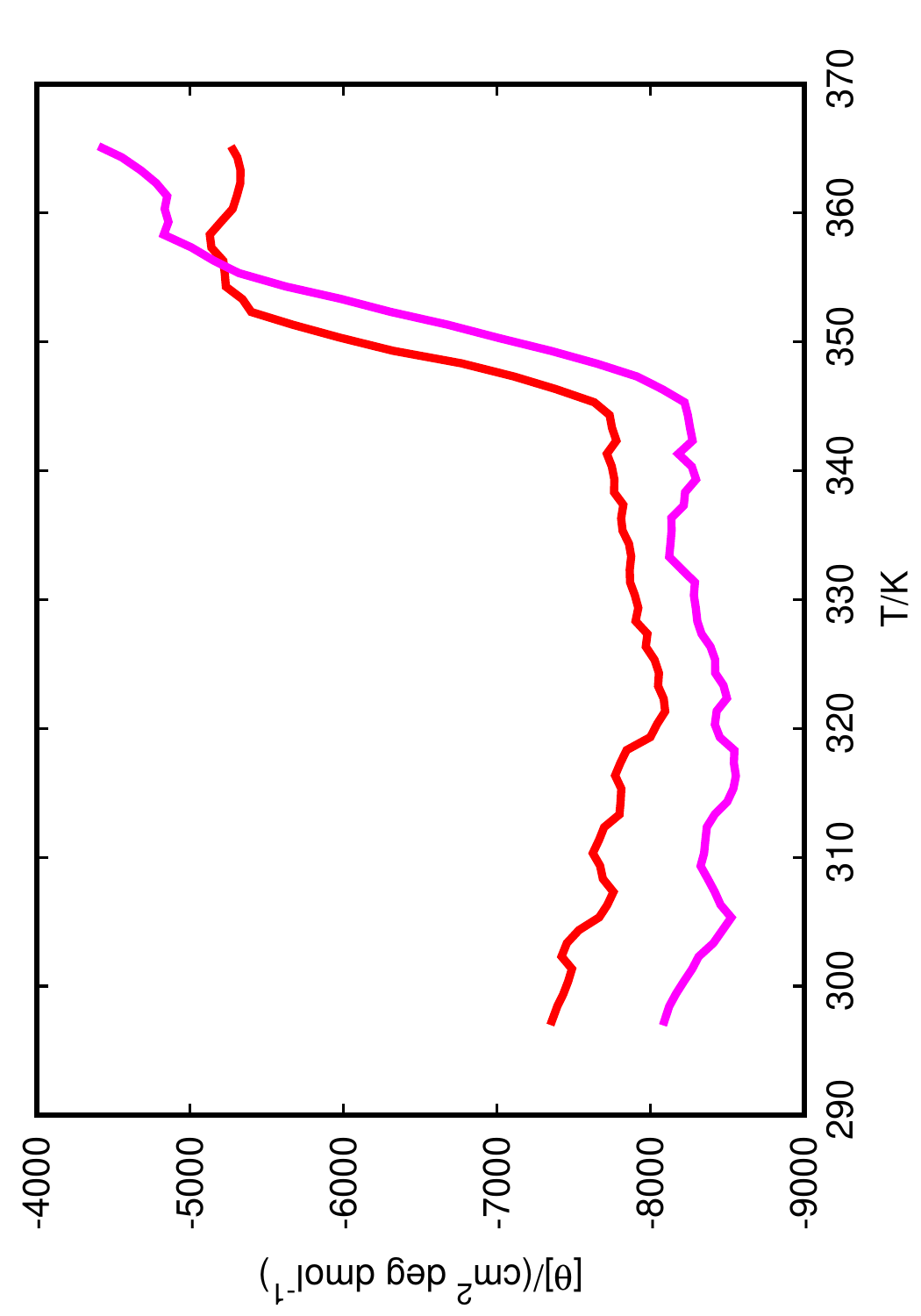}
\caption{(Colour online) The CD melting curves for 0.5 mg/mL HEWL solutions  in 20 mM NaBr solution; comparison between H$_2$O (red), and D$_2$O (purple).} 
\label{fig:NaBr_melt}
\end{figure}

The difference between the melting curve in H$_2$O and D$_2$O is better seen in figure \ref{fig:NaBr_melt}. As expected, the denaturation in deuterated water takes place at a slightly higher temperature compared to H$_2$O, regardless of which exactly type of ions is present. This is due to the stronger hydrophobic effect and consequently the higher thermal stability of the protein in D$_2$O compared to H$_2$O.

Since it had been established previously that the presence of salts can influence the quality of the CD spectra \cite{Bakshi2013}, we have proceeded with a more detailed analysis of the thermal stability of HEWL using DSC measurements.

\subsection{DSC results}
\begin{figure}[htb!]
\centering
\includegraphics[width=7 cm,angle =-90]{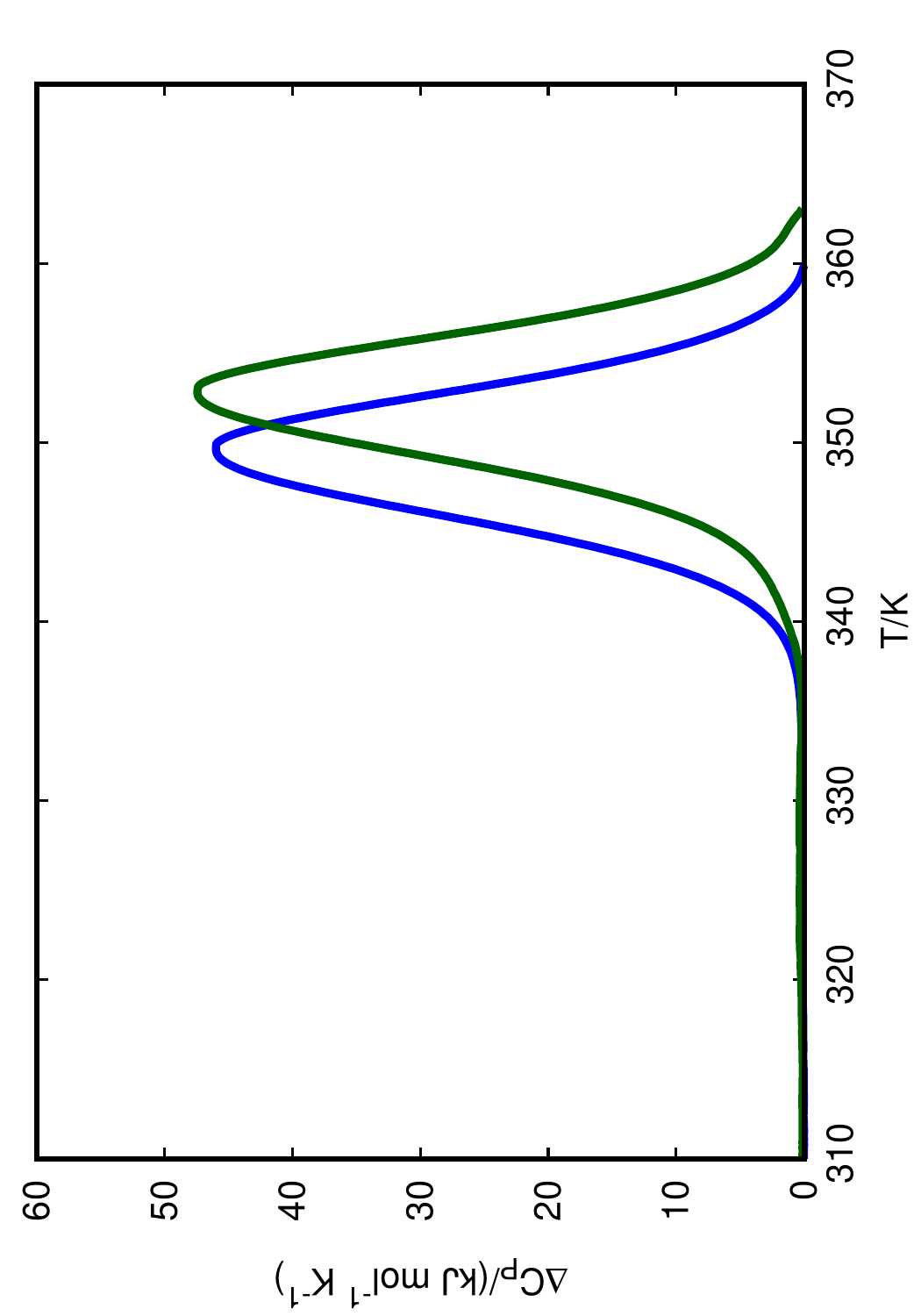}
\caption{(Colour online) The excess heat capacity, $\Delta$C$_p$, obtained by thermally induced HEWL unfolding in 10 mM NaBr solution, determined by DSC. The blue curve shows the results in H$_2$O, and the green curve in D$_2$O.} 
\label{fig:DSC_KBr}
\end{figure}

\begin{figure}[htb!]
\centering
\includegraphics[width=7 cm,angle =-90]{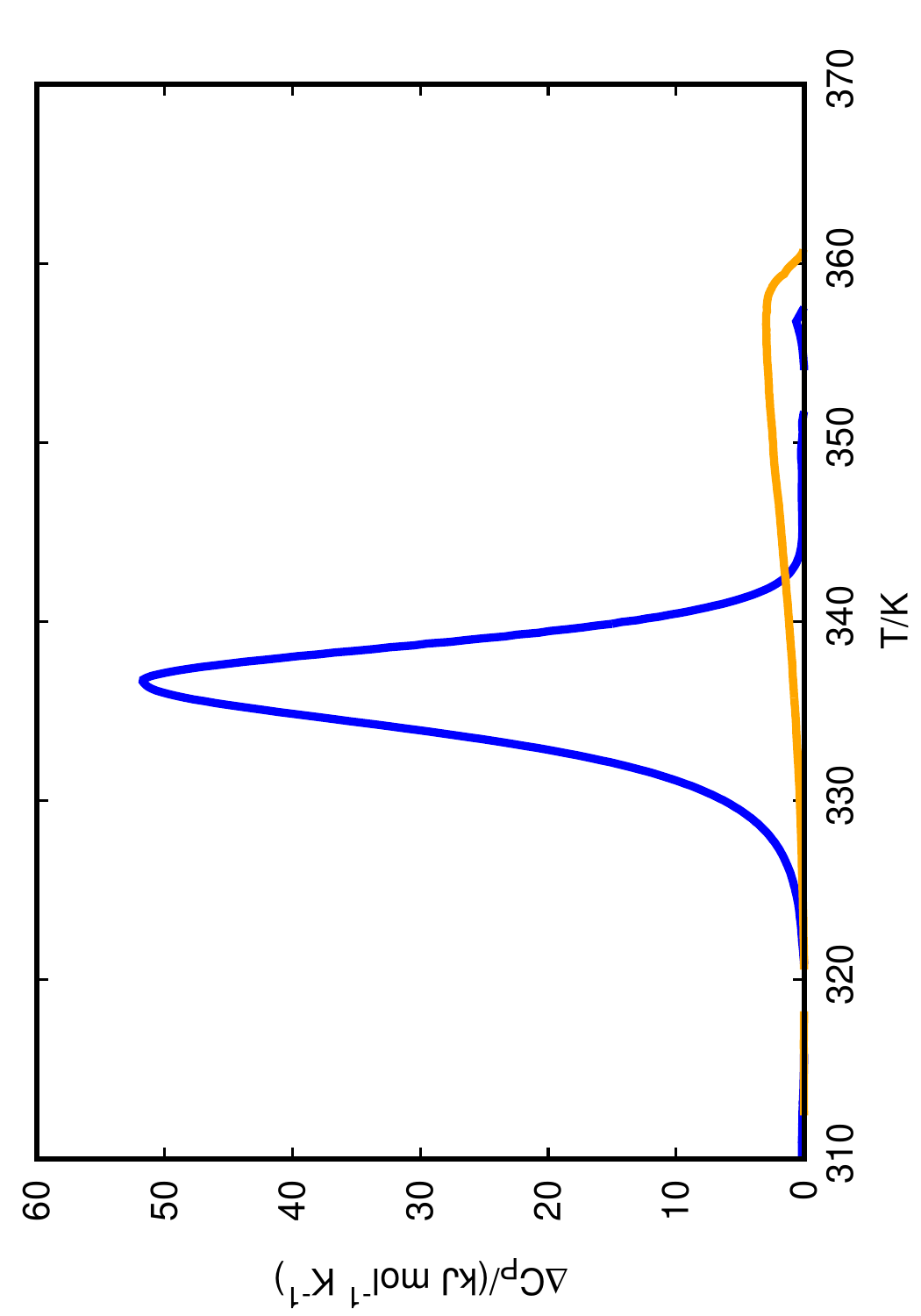}
\caption{(Colour online) The excess heat capacity, $\Delta$C$_p$, obtained by thermally induced HEWL unfolding in 10 mM Na$_2$CO$_3$ aqueous solution. The blue curve shows the heating, and the orange curve shows the cooling curve.} 
\label{fig:DSC_CO3}
\end{figure}

An example of a DSC thermogram for the excess heat capacity of the HEWL unfolding transition obtained by heating the solution containing NaBr is shown in figure \ref{fig:DSC_KBr}. As the temperature increases, the protein excess heat capacity gradually increases until the onset of thermal unfolding, indicated by a sharp peak in $\Delta$C$_p$ corresponding to an endothermic unfolding transition accompanied by a change in the solvent-exposed surface area of the protein. The peak of the transition provides the melting temperature ({T$_\text{m}$}), and the area under the transition provides the enthalpy of unfolding ($\Delta$H) at this temperature, as described in \cite{Cooper2010}. Similar curve shapes were obtained for HEWL solutions in H$_2$O and D$_2$O, both without added salts and in the presence of NaCl or CaCl$_2$, and no significant differences were observed between heating and cooling curves, indicating the reversibility of the denaturation process. An exception was the solution with Na$_2$CO$_3$ salt, where reversibility was not observed (see figure \ref{fig:DSC_CO3}). This agrees with the CD melting curve for this solution, indicating a significant loss of protein structure upon unfolding. The method proposed by Blumlein et al. \cite{Blumlein2013} could be used to estimate the degree of reversibility of HEWL unfolding under these conditions. However, such a quantitative analysis was beyond the scope of the present study, which focused on comparing the thermal stability of HEWL in H$_2$O and D$_2$O in the presence of different salts.

The DSC data for all the solutions studied, together with the calculated thermodynamic parameters are collected in table~\ref{tab:pH_values}. The data are averages over two sets of independent measurements, and the reported uncertainties correspond to standard deviation calculated from independent measurements. Note that in the case of Na$_2$CO$_3$, due to irreversibility of the unfolding, $T_{\text{m}}$ corresponds to the transition temperature, rather than to the equilibrium melting temperature. The reported thermodynamic parameters should therefore be regarded as apparent transition quantities, since irreversible unfolding does not satisfy the equilibrium assumptions underlying the thermodynamic two-state model.

\begin{table}
\begin{center}
\caption{Experimental values of $\Delta$$H$, $\Delta$$S$, and $T_{\text m}$ for unfolding of HEWL, and $\Delta$ C$_p$, as obtained from the General model. The concentration of all salts was 10 mM. Note that due to  irreversibility of the unfolding process in the presence of Na$_2$CO$_3$ apparent transition quantities are given in this case, denoted by *.}
\label{tab:DSC_therm}
\vspace{0.3cm}
\begin{tabular}{ c c c c c}
Solution  & $\Delta$$H$ (kJ/mol)& $\Delta$$S$ (kJ/(mol$\cdot$K)) & $\Delta$ C$_p$ (kJ/(mol$\cdot$K)) & $T_{\text{m}}$ (K)\\ 
H$_2$O &430$\pm$20& 1.23$\pm$0.04& 2.5$\pm$0.3& 350.6$\pm$0.4 \\
H$_2$O + NaCl& 440$\pm$10&1.26$\pm$0.04& 1.1$\pm$0.4 &351$\pm$2\\
H$_2$O + NaBr& 420$\pm$10&1.21$\pm$0.03& 1.7$\pm$0.5 &351$\pm$2\\
H$_2$O + Na$_2$CO$_3$ & 332$\pm$4*& 0.99$\pm$0.1*& / & 337.2$\pm$0.3 \\
H$_2$O + CaCl$_2$& 420$\pm$20& 1.19$\pm$0.07& 2.8$\pm$0.3 & 350.5$\pm$0.4\\

D$_2$O &470$\pm$10& 1.33$\pm$0.04& 4.8$\pm$0.4& 353.0$\pm$0.4 \\
D$_2$O + NaCl& 430$\pm$10&1.22$\pm$0.04&2.6$\pm$0.7 &354$\pm$1\\
D$_2$O + NaBr& 420$\pm$7&1.19$\pm$0.02&2.8$\pm$0.4 &353.5$\pm$0.5\\
D$_2$O + Na$_2$CO$_3$ & 283$\pm$3*& 0.838$\pm$0.008*& / & 338.3$\pm$0.3 \\
D$_2$O + CaCl$_2$& 489.6$\pm$0.4& 1.387$\pm$0.001& 4.9$\pm$0.3 & 352$\pm$1\\
\end{tabular}
\end{center}
\end{table}

Comparison of the melting temperature for HEWL in ordinary and deuterated water shows that the protein is more stable in deuterated water;  the melting temperatures of HEWL with salts are consistently about 2 degrees higher in D$_2$O than in H$_2$O. This is most probably due to the fact that the hydrogen bonds are stronger in D$_2$O, resulting in a stronger hydrophobic effect. This is consistent with previous observations~\cite{Makhatadze1995,Chakrabarti1999,Chen2002}, as well as with the information obtained from our CD measurements.

In all cases, enthalpy and entropy increase during the unfolding, as expected (table \ref{tab:DSC_therm}). 
To facilitate comparison of the thermodynamic parameters between the investigated solutions at a common reference temperature, we have used the general thermodynamic two-state model of unfolding to obtain $\Delta$C$_p$ of unfolding (listed in table \ref{tab:DSC_therm}), from which we have calculated the $\Delta$$H$, $\Delta$$S$, and $\Delta$$G$ of unfolding at 298 K (table \ref{tab:DSC_therm_model}). As expected, $\Delta$$G$ of unfolding is positive in all cases, indicating that the folded conformation is more stable at this temperature.

\begin{table}
\begin{center}
\caption{Thermodynamics of unfolding of HEWL at 298 K, as obtained from the general thermodynamically two-state model. The concentration of all salts was 10 mM.}
\label{tab:DSC_therm_model}
\vspace{0.3cm}
\begin{tabular}{ c c c c}
Solution  & $\Delta$ H (kJ/mol)& $\Delta$ S (kJ/(mol$\cdot$K)) & $\Delta$ G (kJ/mol) \\ 
H$_2$O &300$\pm$20& 0.82$\pm$0.04& 50$\pm$20 \\
H$_2$O + NaCl& 380$\pm$10&1.07$\pm$0.04& 60$\pm$10 \\
H$_2$O + NaBr& 330$\pm$10&0.92$\pm$0.03& 60$\pm$10 \\
H$_2$O + CaCl$_2$& 270$\pm$20& 0.75$\pm$0.07& 50$\pm$20 \\

D$_2$O &200$\pm$10& 0.51$\pm$0.04& 50$\pm$10 \\
D$_2$O + NaCl& 280$\pm$10&0.77$\pm$0.04&60$\pm$10 \\
D$_2$O + NaBr& 265$\pm$7&0.71$\pm$0.02&53$\pm$7 \\
D$_2$O + CaCl$_2$& 225.7$\pm$0.4& 0.577$\pm$0.001& 53.7$\pm$0.4 \\
\end{tabular}
\end{center}
\end{table}

\subsection{Ion specific effects}
\begin{figure}[htb]
\centering
\includegraphics[width=4.5 cm,angle =-90]{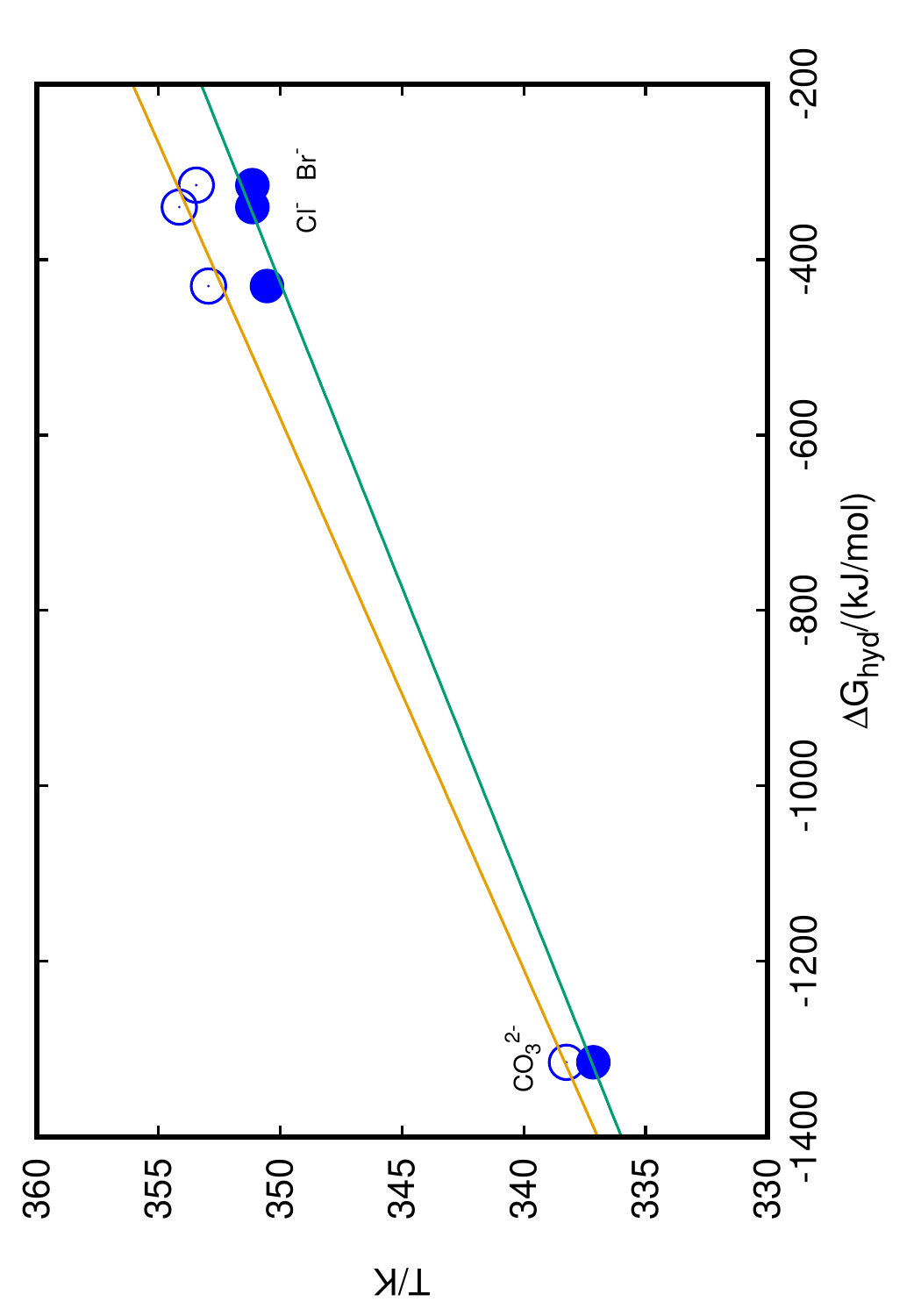}
\includegraphics[width=4.5 cm,angle =-90]{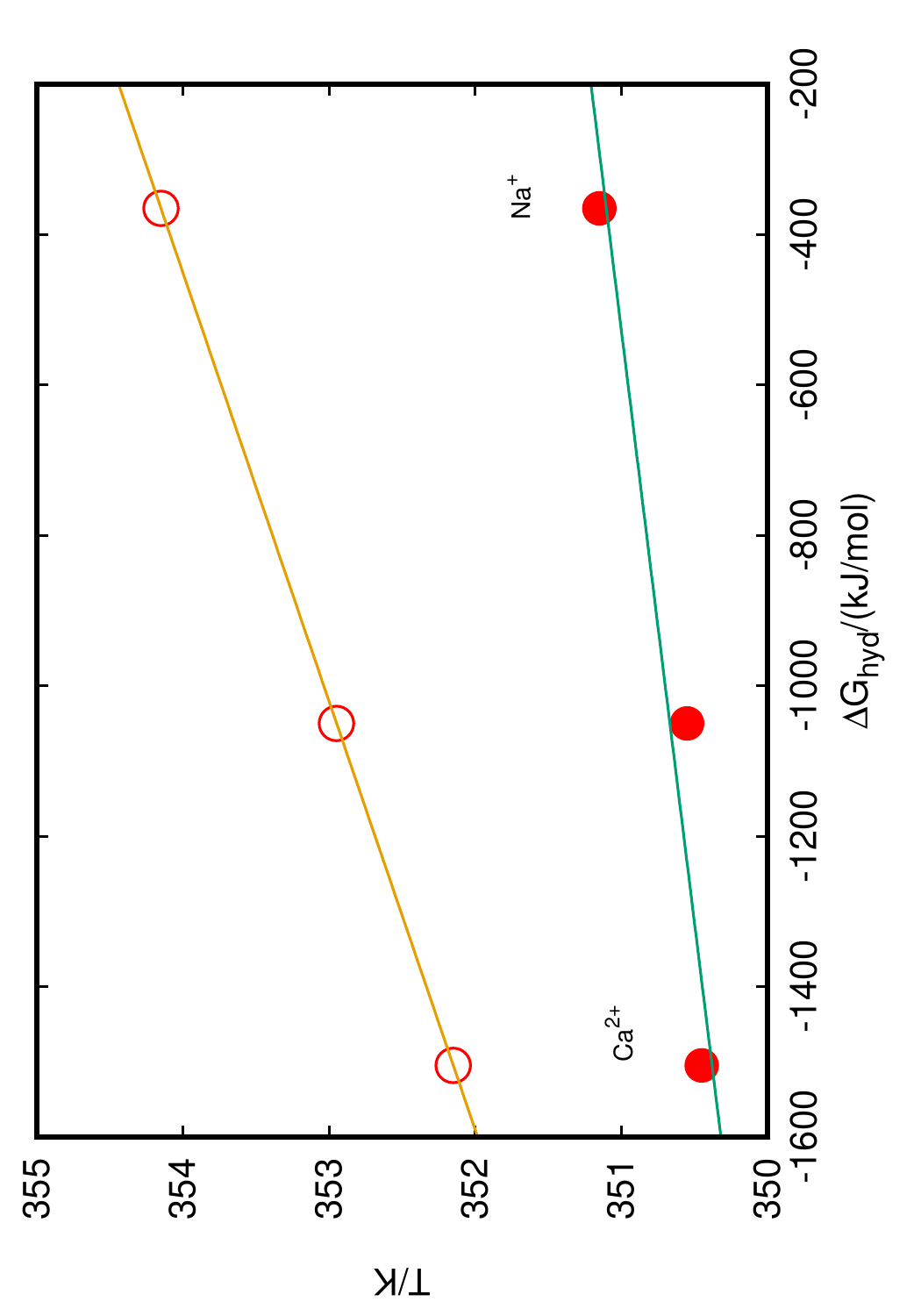}
\caption{(Colour online) The melting temperature as obtained by DSC measurements as a function of free energy of hydration \cite{Marcus1991} of left-hand: anions of sodium salts, and right-hand: cation of chlorides. The full symbols apply to H$_2$O solutions, and the empty symbols apply to D$_2$O solutions. The data for water were also included as a reference point. The lines are merely guides for the eye.} 
\label{fig:Hofmeister}
\end{figure}

To better understand the effect of various ions on the thermal stability of HEWL, we have plotted the melting temperature of HEWL as a function of the free energy of hydration of cations and anions used in this study (figure \ref{fig:Hofmeister}). An approximately linear relationship is observed for both the anions of sodium salts and the cations of chlorides used. This suggests that ion-specific effects depend on the strength with which the salt ions interact with the surrounding water molecules. Ions with very negative free energy of hydration, such as carbonate, and calcium ion, are strongly solvated, being capable to remove water molecules from the protein surface, and this way destabilize the protein structure. The HEWL melting temperatures in D$_2$O are consistently higher than corresponding ones in H$_2$O, indicating higher thermal stability of the protein in the former. This is consistent with smaller values of $\Delta$$H$, and $\Delta$$S$ of unfolding at 298 K for CaCl$_2$, compared to sodium salts (table \ref{tab:DSC_therm_model}): since the protein is partially dehydrated in the presence of CaCl$_2$, less hydrogen bonds are broken upon unfolding.

Inspite relatively large statistical error in melting temperatures, from figure \ref{fig:Hofmeister} one can observe that the difference in the melting temperature between the two solvents is larger in the presence of chaotropic ions, compared to the kosmotropic ones which indicates the importance of hydrogen and deuterium bond, respectively; while the kosmotropic ions are highly solvated, water tends to form clathrates around chaotropic ions \cite{Hribar2002} that are more stable in deuterated water due to the stronger deuterium bond compared to the hydrogen one. The chaotropic ions as such do not interact directly with the solvent on the protein surface, and stabilize the thermal stability of HEWL (see figure \ref{fig:Hofmeister}). On the other hand, the de/hydration of protein surface due to strong kosmotropic ion solvation is mainly responsible for the hydrophobic destabilization of the protein, in H$_2$O, as well as in D$_2$O. While this molecular mechanism is valid within the salt concentration range studied here, different effects of ions are observed at very high/low concentrations \cite{Bye2013}.

As such, the observed trends suggest a possible interaction between solvent isotope and salt identity, although to generalize these conclusions, additional measurements would be required to improve the accuracy of the results.

\section{Conclusion}

The influence of the hydrophobic effect on the thermal stability of HEWL in H$_2$O and D$_2$O was studied in the presence of different salts (NaCl, NaBr, CaCl$_2$, and Na$_2$CO$_3$) in order to elucidate the role of deuterated water in stabilizing the native protein structure. Although in the case of Na$_2$CO$_3$ salts due to the pH change, the protein charge effect cannot be excluded, the results indicate that kosmotropic ions at the salt concentration studied decrease the thermal stability of HEWL, while chaotropic ions increase protein stabilization. The results indicate that the kosmotropic ions in our study partially desolvate the protein surface, thereby reducing its thermal stability. Due to stronger deuterium bonds, compared to hydrogen ones, the effect is stronger in the deuterated water. Although these observations are consistent with broader solvent isotope and ion-specific effects reported in the literature, caution should be exercised when extending these conclusions to proteins with substantially different structural and physicochemical properties. These findings also highlight several issues that could be addressed in future studies. In particular, distinguishing ion-specific hydration effects from pH-dependent changes in protein charge would be important for understanding the pronounced destabilization observed in the presence of Na$_2$CO$_3$. Systematic measurements at controlled pH values could help clarify the relative contributions of these effects to HEWL thermal stability. Complementary experimental techniques, such as dynamic light scattering (DLS) and small-angle X-ray scattering (SAXS), could provide additional information on protein aggregation and structural changes under different solvent conditions. At the molecular level, molecular dynamics simulations could offer insights into ion distributions near the protein surface, changes in protein hydration, and solvent-mediated interactions. Combining these approaches with CD and DSC measurements would provide a more comprehensive understanding of the interplay between solvent isotope effects, ion-specific interactions, and protein thermal stability.

\section{Acknowledgements}
S.B., T.M., and B.H.-L. acknowledge the support from the National Institutes of Health (NIH) RM1 award ``Solvation modelling for next-gen biomolecule simulations'' (grant No.\ RM1GM135136).

\ukrainianpart
\title{Вплив ізотопного складу води та солей на термічну стабільність лізоциму курячого яєчного білка}
\author[Л. Райтеріч, С. Брудар, Т. Майдіч, Б. Грібар-Лі]{Л. Райтерич, С. Брудар, Т. Майдич, Б. Грібар-Лі}
\address{
	Факультет хімії та хімічної технології, Люблянський університет, Вечна пот 113, SI-1000 Любляна, Словенія
}

\makeukrtitle
\begin{abstract}
	Вплив гідрофобного ефекту на термічну стійкість лізоциму курячого яєчного білка (HEWL) у звичайній воді (H$_2$O), дейтерованій воді (D$_2$O), а також у присутності різних солей (NaCl, NaBr, CaCl$_2$ та Na$_2$CO$_3$) досліджувався методами кругового дихроїзму (КД) та диференціальної скануючої калориметрії (ДСК). Отримані результати узгоджуються з термодинамічними принципами розгортання білкових молекул. Вимірювання методами КД та ДСК показали, що на зміни вторинної структури та термодинамічні параметри (ентальпію, ентропію, вільну енергію) суттєво впливають розчинник і присутні в ньому іони. У всіх досліджених системах D$_2$O підвищувала термічну стабільність HEWL порівняно з H$_2$O, про що свідчать вищі температури плавлення та відмінності в термодинамічних параметрах розгортання білка в цих двох розчинниках. Спостережувана стабілізація узгоджується з тим, що гідрофобні взаємодії в D$_2$O є сильнішими, ніж у H$_2$O. Натомість, вплив розчинених іонів залежав від їхніх гідратаційних властивостей; виявлені закономірності зміни термічної стійкості білка вказують на зв’язок із вільними енергіями гідратації іонів. Ці результати свідчать, що як ізотопне заміщення в розчиннику, так і специфічна для кожного іона гідратація відіграють важливу роль у визначенні термічної стійкості HEWL.
	\keywords лізоцим білка курячого яйця (HEWL), гідрофобний ефект, іон-специфічні ефекти, дейтерована вода
\end{abstract}
\end{document}